\documentclass[conference,letterpaper,10pt]{IEEEtran}
\usepackage[utf8]{inputenc}
\usepackage[T1]{fontenc}
\usepackage{graphicx}
\graphicspath{{figs/}}
\usepackage{booktabs}
\usepackage{array}
\usepackage{tabularx}
\usepackage{multirow}
\usepackage{textcomp}
\usepackage{xcolor}
\usepackage{url}
\usepackage{cite}
\usepackage[nopatch=eqnum]{microtype}

\newcommand{\figfile}[2]{\IfFileExists{figs/#1}{\includegraphics[width=#2]{#1}}%
  {\fbox{\parbox[c][0.4\columnwidth][c]{\dimexpr#2-2\fboxsep-2\fboxrule}{\centering\small #1 not generated yet}}}}
\begin{document}

\title{Characterizing Grouped-Query Attention on Bank-Level Processing-in-Memory}

% Anonymous author block for double-blind review.
\author{
\IEEEauthorblockN{
Gunjan Jha\textsuperscript{1},
Anshul Jha\textsuperscript{2},
Jeeho Ryoo\textsuperscript{3},
Eugene John\textsuperscript{1}
}
\IEEEauthorblockA{
\textsuperscript{1}The University of Texas at San Antonio, USA\\
\textsuperscript{2}University of the Pacific, California, USA\\
\textsuperscript{3}Fairleigh Dickinson University,
Vancouver Campus, Canada
}
\IEEEauthorblockA{
\texttt{gunjan.jha@my.utsa.edu},
\texttt{ajha@pacific.edu}\\
\texttt{j.ryoo@fdu.edu},
\texttt{Eugene.John@utsa.edu}\\
}
}

\maketitle

% Abstract and Index Terms.
\begin{abstract}
Bank-level processing-in-memory (PIM) accelerates the attention layers of large language model (LLM) inference by computing next to the DRAM banks, but existing PIM designs were evaluated with multi-head attention, in which every query head has its own key/value head. Most current LLMs use grouped-query attention (GQA), in which several query heads share one key/value head, and many add mixture-of-experts layers. This paper determines how these two changes affect the performance and benefit of bank-level PIM for LLM inference, in order to identify when PIM remains beneficial and to derive guidance for future PIM architectures, compiler mapping strategies and the placement of model layers across hardware. We characterize these layers on two bank-level PIM designs with command-level simulation and the tiling search of a PIM compiler, which separates the cost set by the hardware from the cost set by the data mapping. The cost of GQA depends less on the group size than on how many key/value heads each device holds. With enough of them to occupy every group of banks, attention stays within 9\% of its multi-head time. With fewer, every query needs its own pass over the same bank rows at short context, which no mapping avoids, and its own copies across the device at long context, where a tuned mapping is up to 2.01$\times$ faster than a fixed one. A predictor trained on multi-head shapes picks the best mapping for at most 46\% of GQA kernels. Against a GPU that reuses the key/value data, PIM attention is only slightly faster, and expert layers gain from PIM only up to 4 to 8 tokens per expert, depending on the GPU baseline.
\end{abstract}


% Section 1. Introduction. Budget: 1.0 page. Exhibit: Fig. 1 (overview of the problem: attention variants and GQA on a PIM device; no results).
\section{Introduction}
\label{sec:intro}

Each decode step of large language model (LLM) inference ~\cite{yuan2024llm} performs one general matrix-vector multiplication (GEMV) ~\cite{zhang2025efficient} per attention head over the key and value (K/V) matrices of every request, at about one operation per byte (Op/B)~\cite{attacc}. Bank-level processing-in-memory (PIM) ~\cite{mutlu2022modern} ~\cite{kim2022overview} targets this operation with compute units next to the DRAM banks. AttAcc~\cite{attacc} pairs a GPU with high bandwidth memory (HBM) devices ~\cite{jun2017hbm} that carry a GEMV unit at every bank and runs the attention layers on these units, and Samsung HBM-PIM~\cite{hbmpim} is a commercial PIM-enabled HBM device that shares one floating-point unit between two banks. Each unit reads only its local banks, so the Host GPU's data layout must be rearranged for them, at a cost that depends on how the tensors are partitioned across groups of banks. DCC~\cite{dcc} is a PIM compiler that searches these partitions jointly with the order of computation and runs inference up to 2.74$\times$ faster than AttAcc's fixed partition. Both AttAcc and DCC, however, were evaluated only with multi-head attention (MHA) ~\cite{cordonnier2020multi}, in which every query head has its own K/V head.

% Fig. 1 is placed here, after the first paragraph, so that it floats to the top of the right column of page 1.
\begin{figure}[!t]
\centering
\figfile{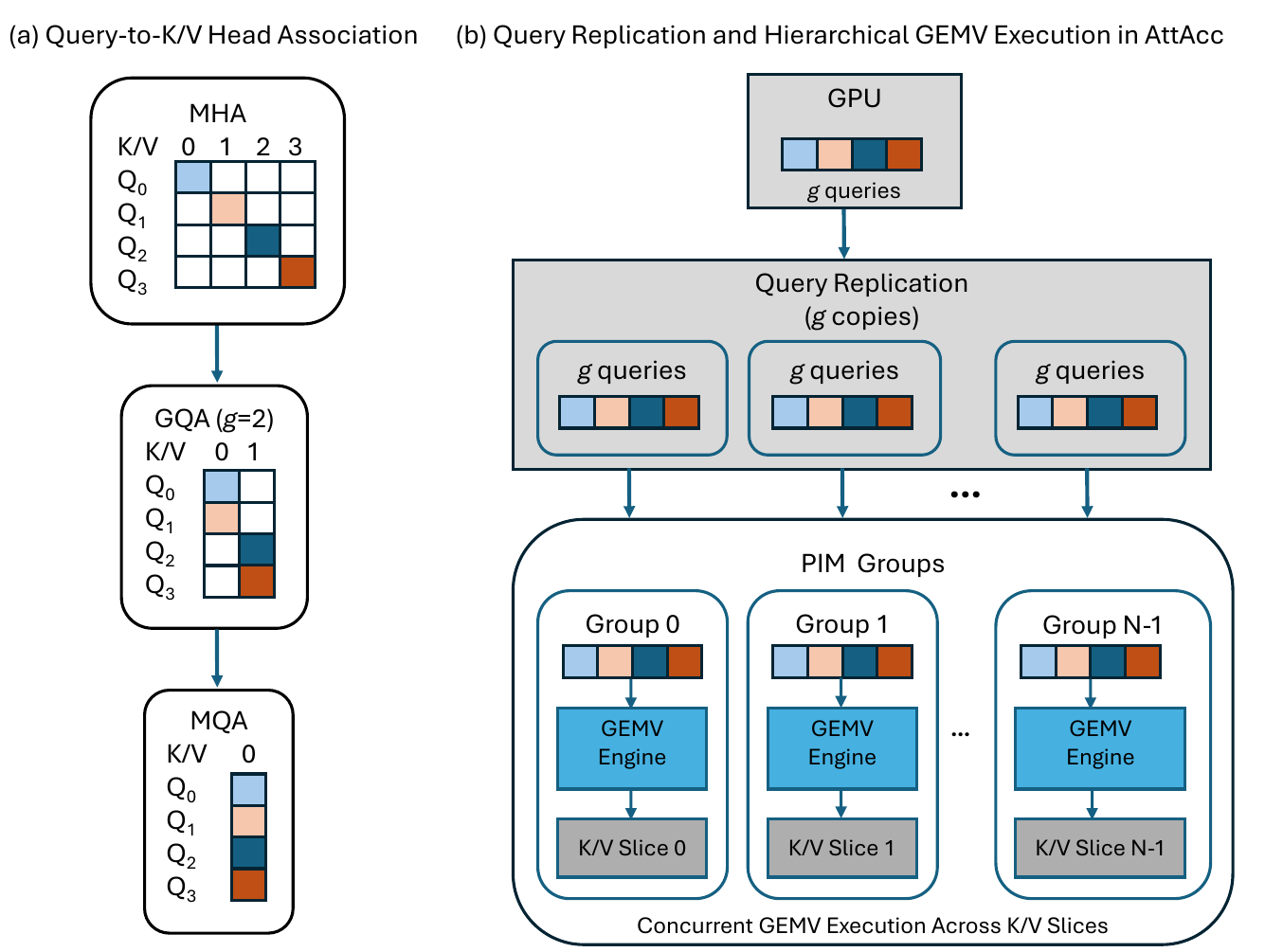}{\columnwidth}
\caption{Overview. (a) Query heads and K/V heads in MHA, GQA and MQA. (b) One K/V head and its $g$ queries on a bank-level PIM device.}
\label{fig:overview}
\end{figure}

Current open-weight LLMs use grouped-query attention (GQA)~\cite{ainslie2023gqa}, in which a group of $g$ query heads shares one K/V head, and some add mixture-of-experts (MoE) layers ~\cite{mu2025comprehensive}. Llama-3-70B and Qwen2.5-72B use $g=8$~\cite{grattafiori2024llama,qwen2025qwen2}, and Mixtral-8x7B uses $g=4$ and routes each token to 2 of 8 experts~\cite{jiang2024mixtral}. GQA raises the Op/B of attention to 4--8~\cite{duplex}. AttAcc therefore expects its benefit to shrink as $g$ grows~\cite{attacc}, and Duplex finds that bank-level PIM has too few compute units for Llama-3~\cite{duplex}, but both results come from a single data mapping.

Fig.~\ref{fig:overview} shows why the mapping matters. Fig.~\ref{fig:overview}a draws MHA, GQA with $g=2$ and MQA ~\cite{ainslie2023gqa} ~\cite{shazeer2019fast} from top to bottom as grids with one row per query head ($Q_0$ to $Q_3$) and one column per K/V head, in which a colored square marks the K/V head that a query reads. Fig.~\ref{fig:overview}b shows one K/V head and its $g$ queries on a bank-level PIM device. The K/V head is split into slices, one per PIM group (bottom box), and the GEMV unit of each group multiplies its slice with the queries in its buffer. The GEMV unit next to each bank holds one input vector at a time~\cite{attacc}, so each of the $g$ queries makes its own pass of multiply-accumulate (MAC) commands ~\cite{he2020newton} over the same rows. The queries start in the GPU (top) and must be copied into every group that holds a slice (middle box), which takes \texttt{LD} and \texttt{ST} commands. GQA leaves fewer K/V heads to spread over the 16 PIM groups of a device, so a mapping must either keep a K/V head in few groups, which repeats the MAC passes there, or split it, which adds query copies.

We measure how GQA and MoE change these costs on bank-level PIM and how much of them a mapping chosen by DCC's tiling search removes. We extend DCC's PIM simulation to GQA and compare a fixed mapping with the best mapping that DCC finds, which we call the tuned mapping, for single kernels and for end-to-end inference. Whether GQA costs anything depends on how the number of K/V heads that a device holds, summed over the batch, compares with the number of PIM groups. With fewer K/V heads than PIM groups, short contexts are dominated by the repeated MAC passes, which every mapping must make, and long contexts by the query copies, which a tuned mapping reduces well below those of the fixed mapping. MoE expert layers remain MAC-bound at every number of tokens per expert. The contributions of this paper are as follows.
\begin{itemize}
\item We characterize GQA attention on bank-level PIM at command level and identify the K/V-head count that separates MAC-bound from data-movement-bound attention.
\item We derive a simple mapping rule from the structure of the best tilings, which finds the best tiling for most GQA shapes without a search.
\item We show that GQA lowers the end-to-end speedup that PIM can reach rather than its efficiency, so which layers run on PIM matters more than the attention mapping.
\end{itemize}

% Fig. 2 (Section II-A) is defined here so that it floats to the top of the right column of page 2.
\begin{figure}[!t]
\centering
\figfile{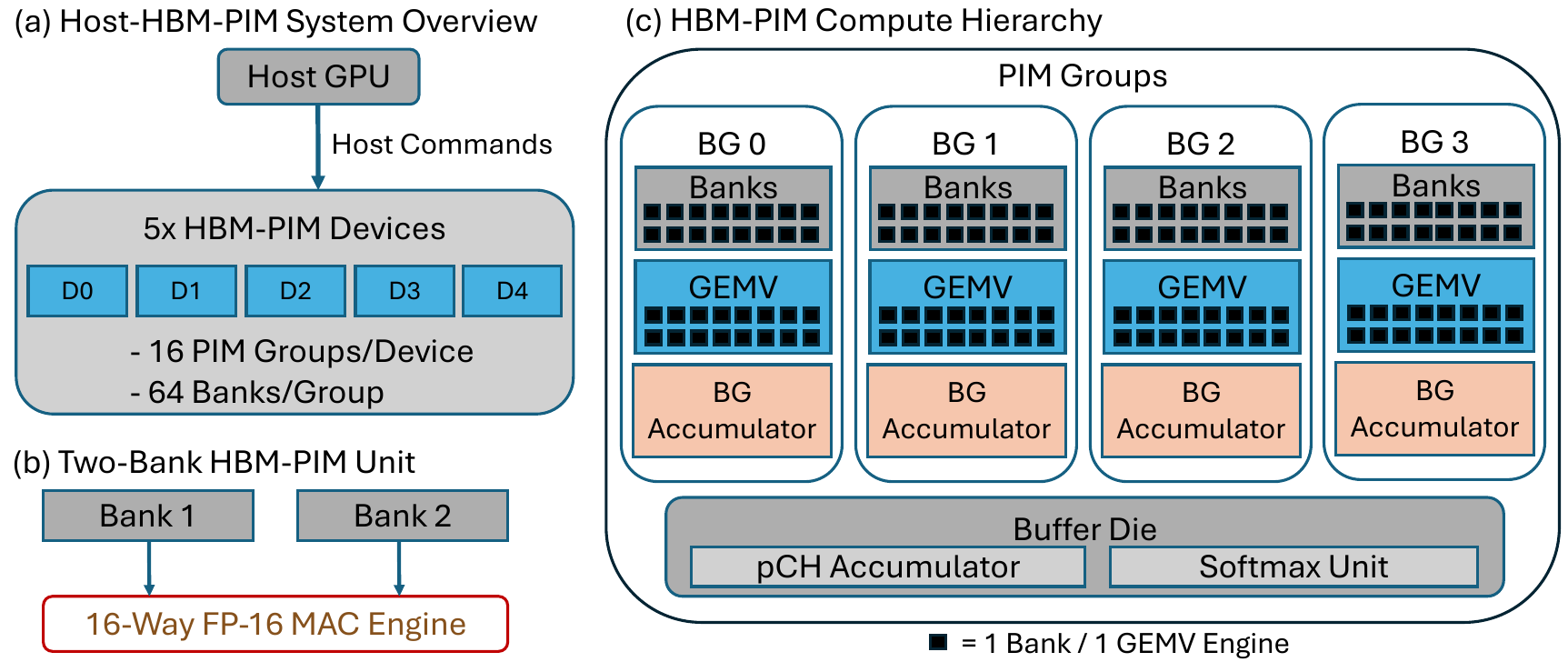}{\columnwidth}
\caption{Bank-level PIM. (a) System. (b) Two banks sharing one compute unit in HBM-PIM. (c) PIM groups of one device.}
\label{fig:bg-pim}
\end{figure}

% Section 2. Background. Budget: 0.75 page. Exhibits: Figs. 2 and 3 (diagrams, scripts/fig_bg_pim.py and fig_bg_dcc.py).
\section{Background}
\label{sec:background}

\subsection{Bank-Level PIM for Attention}
\label{sec:bg-pim}

A bank-level PIM ~\cite{kim2022overview} device places compute units next to the DRAM banks ~\cite{kim2012case} of a memory device, and a Host processor offloads memory-bound kernels to them~\cite{attacc,hbmpim}. Fig.~\ref{fig:bg-pim} shows such a system. In Fig.~\ref{fig:bg-pim}a, a Host GPU (top) sends commands to five PIM-enabled HBM devices~\cite{ryu202316} (D0 to D4), each with 16 PIM groups of 64 banks, where a PIM group is a set of banks that work on one part of the data. Fig.~\ref{fig:bg-pim}c shows the PIM groups of one device in the design of AttAcc~\cite{attacc}. In each group, every bank (gray) has its own GEMV unit (blue) below it, which multiplies the data read from the bank with an input vector held in its buffer, and each black square stands for one bank and its GEMV unit. In AttAcc, a GEMV unit has 16 FP16 multipliers and 16 FP16 adders~\cite{attacc}. An accumulator per bank group (orange) combines the partial results of its banks, and the buffer die (bottom) holds an accumulator per pseudo-channel and a softmax unit, so that the whole attention layer can run on the PIM side~\cite{attacc}.

% Fig. 3 (Section II-B) is defined here, in the right column of page 2, so that it floats to the top of the left column of page 3.
\begin{figure}[!t]
\centering
\figfile{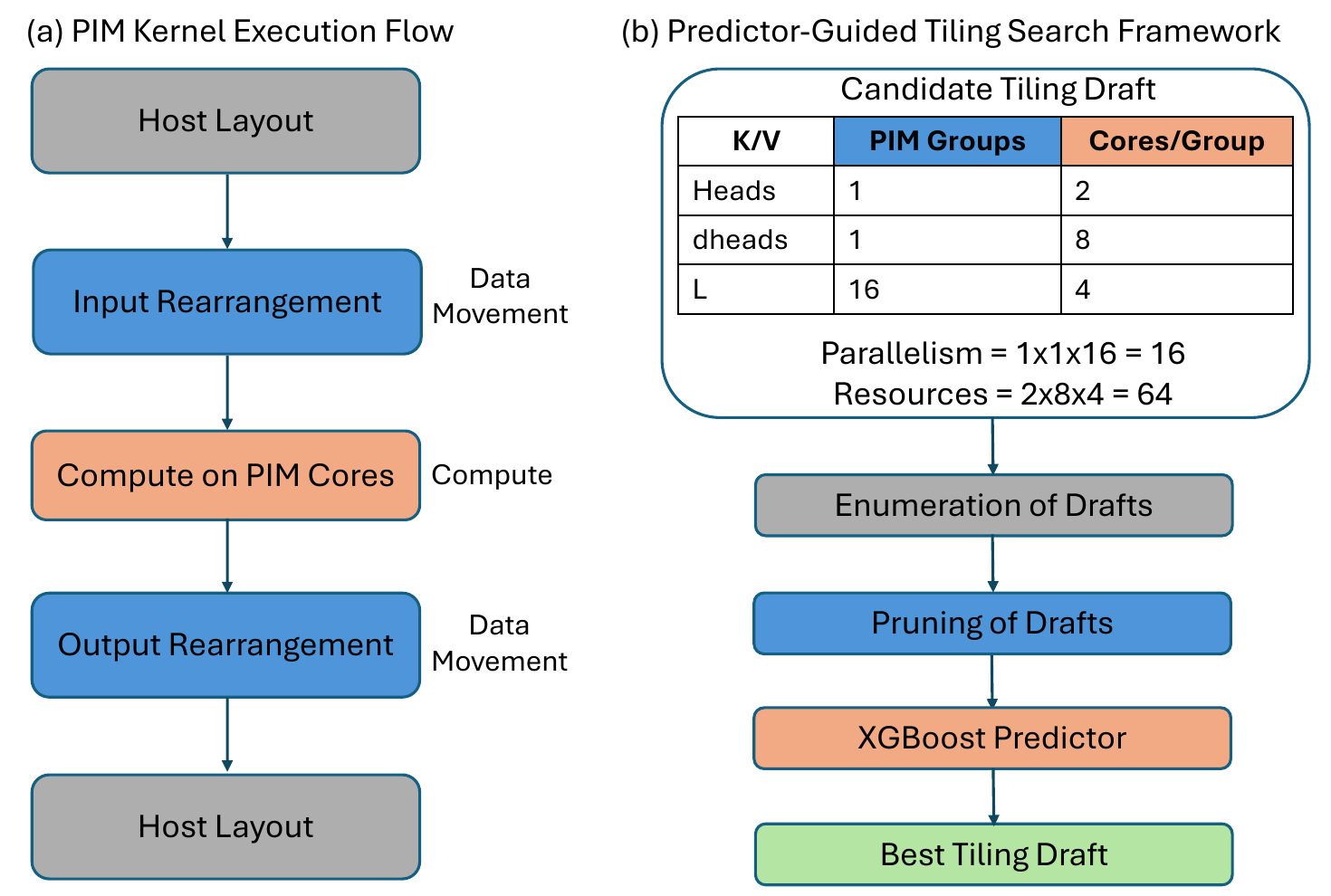}{\columnwidth}
\caption{Data-centric compilation for PIM. (a) Steps of a PIM kernel. (b) One tiling draft and the tiling search.}
\label{fig:bg-dcc}
\end{figure}

The Host drives the PIM units with commands (arrow in Fig.~\ref{fig:bg-pim}a). \texttt{PIM\_WR\_GB} writes an input vector into the GEMV buffers, \texttt{PIM\_MAC\_AB} performs a multiply-accumulate in all banks at once, \texttt{PIM\_MV\_SB} moves results to the softmax buffer, and \texttt{LD} and \texttt{ST} rearrange data between the Host and PIM layouts. How the matrices of a kernel are partitioned across PIM groups, bank groups and banks determines how many of these commands the kernel needs. AttAcc, for example, maps each attention head to one device and partitions the key and value matrices in a fixed way at each level~\cite{attacc}~\cite{kwon202125}. Other designs share one compute unit among several banks. In Samsung HBM-PIM (Fig.~\ref{fig:bg-pim}b), two banks share one 16-way FP16 MAC unit~\cite{hbmpim}, and without a softmax unit~\cite{bridle1990probabilistic}, HBM-PIM can run the GEMVs of attention but not the whole layer~\cite{dcc}.

\subsection{Data-Centric Compilation for PIM}
\label{sec:bg-dcc}

A PIM kernel runs in three steps~\cite{dcc}, shown from top to bottom in Fig.~\ref{fig:bg-dcc}a. Input data are rearranged from the Host layout into a layout in which each PIM core finds its operands in its own bank (blue, \texttt{LD} and \texttt{ST} commands), the PIM cores compute (orange, PIM commands), and the output is rearranged back. A compute schedule that is efficient in isolation can require an expensive rearrangement, so data-centric compilers such as DCC~\cite{dcc} search the data partitioning and the compute schedule together.

Such a compiler describes a device as PIM groups of PIM cores, where a core is one compute unit and its bank~\cite{dcc}. A tiling draft assigns each dimension of a kernel a number of PIM groups, a number of cores per group and a remainder that each core processes in sequence. For attention, the dimensions are the heads, the head dimension $d_{head}$ and the sequence length $L$. The table at the top of Fig.~\ref{fig:bg-dcc}b gives one draft for a device with 16 PIM groups of 64 cores and a kernel with 2 K/V heads, $d_{head}=128$ and $L=2048$. Each row gives the PIM groups and the cores per group of one dimension, each core processes the rest of that dimension in sequence, and the two lines below the table check that the group column multiplies to the 16 groups and the core column to the 64 cores of a group. This draft splits the sequence over all 16 groups and places the two K/V heads on different cores of each group. The boxes below the table show the search from top to bottom. The compiler enumerates drafts by depth-first search, prunes drafts with identical data tiles, with per-core sizes that are not a multiple of the SIMD width, or with the same worst-performing core as another draft, and selects the draft with the lowest time predicted by a learned model~\cite{chen2016xgboost, dcc}.

\subsection{Grouped-Query Attention and Mixture of Experts}
\label{sec:bg-gqa}

In MHA, each query head attends to its own K/V head~\cite{vaswani2017attention}. Multi-query attention (MQA) shares one K/V head among all query heads~\cite{mqa}, and GQA shares one K/V head among a group of $g$ query heads~\cite{ainslie2023gqa}. At each decode step, the $2L\,d_{head}$ elements of a K/V head are multiplied by $g$ query vectors instead of one, so the Op/B of attention rises from about 1 for MHA to 4--8 for current group sizes~\cite{duplex}. An MoE layer replaces the feed-forward network with several experts and a router that sends each token to a few of them~\cite{shazeer2017outrageously}, 2 of 8 in Mixtral-8x7B~\cite{jiang2024mixtral}. At decode time, each expert layer is a matrix multiplication whose weight matrix is shared by the few tokens routed to it~\cite{duplex}. For a bank-level PIM device, both cases have the same shape, with one matrix stored in the banks and several input vectors that reuse it.

% Section 3. Methodology. Budget: 1.15 pages. Exhibits: Fig. 4, Tables I-II.
\section{Methodology}
\label{sec:method}

\subsection{Simulated System}
\label{sec:method-sim}

We use the simulation framework of DCC~\cite{dcc}, which extends AttAcc's simulator~\cite{attacc} on Ramulator~2.0~\cite{ramulator2} with AttAcc and HBM-PIM backends. The trace generator of each backend turns a tiling draft into PIM and \texttt{LD}/\texttt{ST} commands, and Ramulator~2.0 times them at command level. Table~\ref{tab:system} lists the simulated system, which follows DCC with one A100 GPU and five HBM3 PIM devices with 80\,GB of memory in total~\cite{dcc}. The default timing (\texttt{HBM3\_5.2Gbps}) allows one all-bank MAC command every 6 cycles ($n_{CCDAB}=6$) to stay within the power budget of the device, and we also evaluate a timing without this constraint (\texttt{HBM3\_5.2Gbps\_NPC}, $n_{CCDAB}=4$). All results use FP16 data and $d_{head}=128$.

\begin{table}[!t]
\caption{Simulated system}
\label{tab:system}
\centering\footnotesize
% Organization and timing from the simulator: preset HBM3_8Gb_2R with 16 channels and HBM3_5.2Gbps
% (simulator/src/Ramulator2/AttAcc/src/dram/impl/HBM3-PIM.cpp, attacc_trace_gen/gen_trace_AttAcc_ATTN.py).
% GPU parameters from simulator/src/inference/config.py (GPUType.A100a). DCC Section 5 describes the same
% device as "16 pseudo-channels (pCH), 2 ranks per pCH, 2 bank groups per rank and 4 banks per bank group
% (64 banks per pCH)"; the simulator levels are channel (16), pseudo-channel (2), rank (2), bank group (4), bank (4).
\begin{tabularx}{\columnwidth}{@{}l >{\raggedright\arraybackslash}X@{}}
\toprule
Host GPU & One A100 as modeled in the AttAcc simulator, 108 SMs, 312 TFLOPS FP16, 80\,GB, 3352\,GB/s \\
PIM devices & Five HBM3 devices, 16\,GB each, 5.2\,Gb/s per pin \\
Organization & 16 channels per device, each with 2 pCHs $\times$ 2 ranks $\times$ 4 BGs $\times$ 4 banks (64 banks) \\
DCC resources & 16 PIM groups $\times$ 64 PIM cores per device \\
Timing (cycles) & $n_{CL}=n_{RCD}=n_{RP}=19$, $n_{CCDL}=4$, $n_{BL}=2$, $n_{CCDAB}=6$ (default) or 4 (no power constraint) \\
AttAcc PIM & One GEMV unit per bank (16 FP16 multipliers), one softmax unit per device \\
HBM-PIM & One 16-way FP16 FPU per two banks \\
\bottomrule
\end{tabularx}
\end{table}

% Fig. 4 uses [t] without !, so that the one-float-per-column limit keeps it out of the column that holds Table I.
\begin{figure}[t]
\centering
\figfile{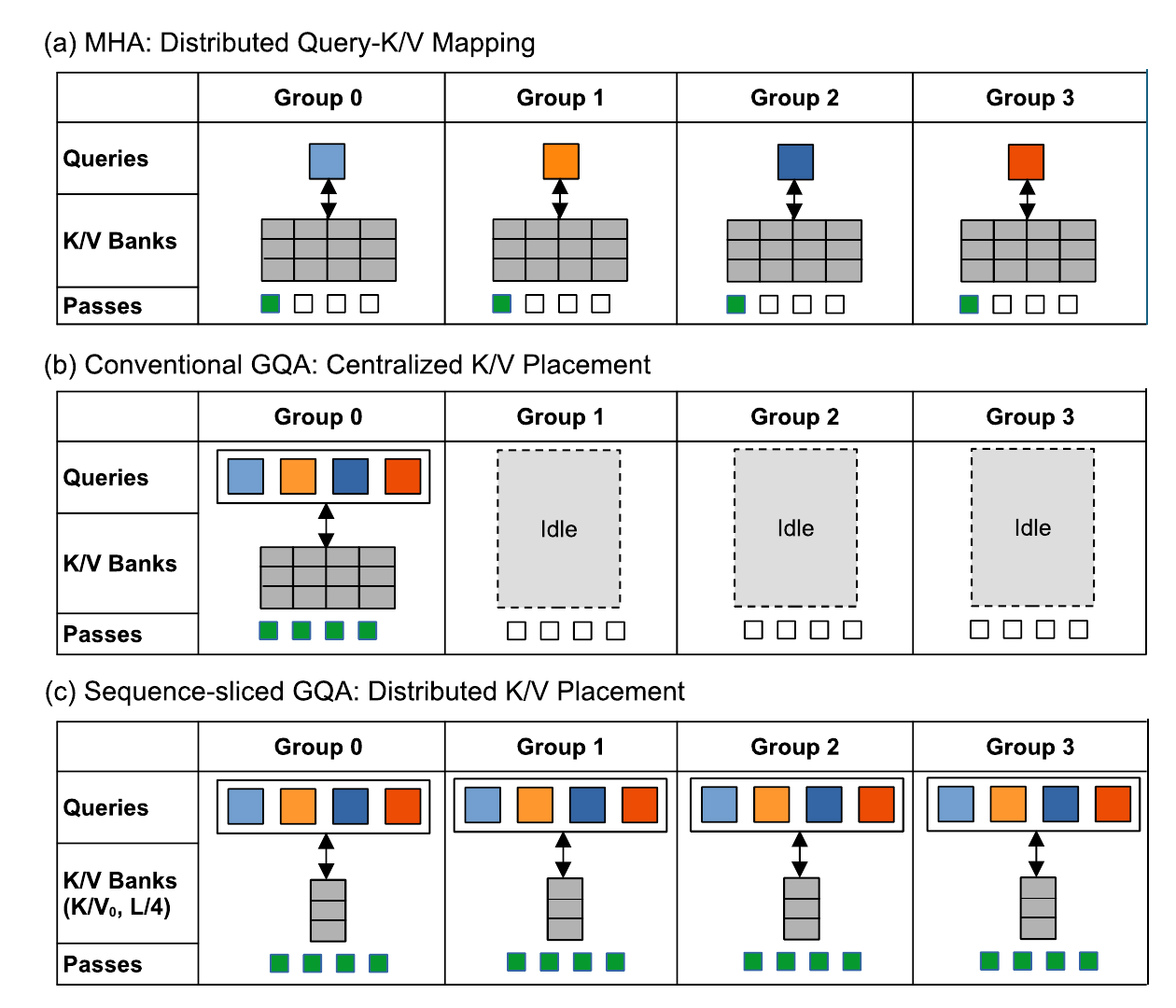}{\columnwidth}
\caption{Placement of K/V heads and queries on four PIM groups for (a) MHA, (b) GQA with head-wise placement and (c) GQA with sequence-wise placement.}
\label{fig:mapping}
\end{figure}

\subsection{Mapping a GQA Group to PIM Commands}
\label{sec:method-gqa}

For GQA, we let the head dimension of DCC's attention tiling index K/V heads, so each K/V matrix is stored in the banks once per group of $g$ query heads. Each query of a group is modeled as an additional head mapped to the same PIM cores. It is written to the GEMV buffers with one \texttt{PIM\_WR\_GB} per core, and the GEMV units make one full pass of \texttt{PIM\_MAC\_AB} commands over the K/V rows in their banks, since a GEMV unit combines bank data with one input vector held in its buffer~\cite{attacc}. The score and context GEMVs therefore run $g$ times over the same rows, and the rearrangements move $g$ query and result vectors per K/V head. Reading a bank row once for several queries would not shorten these passes, because each query still needs its own multiplications and the 16 multipliers of a GEMV unit are busy in every pass. Only more multipliers per bank would. With $g=1$, the extended generator emits the same commands as DCC's generator. The same rule applies to any GEMV whose matrix is shared by several input vectors, including HBM-PIM and the MoE expert layers of Mixtral-8x7B, with the tokens routed to an expert in place of $g$.

Fig.~\ref{fig:mapping} shows how K/V heads and their queries occupy four PIM groups. Each panel is one placement and each column one PIM group, with the queries written to its buffer (colored squares, top row), the part of a K/V head stored in its banks (gray, middle row) and its MAC passes (filled squares, bottom row). In MHA (Fig.~\ref{fig:mapping}a), each group holds its own K/V head and makes one pass. Figs.~\ref{fig:mapping}b and~c hold one K/V head with $g=4$ queries. The head-wise placement (Fig.~\ref{fig:mapping}b) keeps the K/V head in Group~0, which makes four passes while Groups~1 to~3 stay idle. The sequence-wise placement (Fig.~\ref{fig:mapping}c) splits the head into four slices of $L/4$ rows, so all groups work, but each receives all four queries and makes four passes over its slice.

\subsection{Fixed and Tuned Mappings}
\label{sec:method-mappings}

We compare two mappings of each attention kernel. The fixed mapping is the default of AttAcc~\cite{attacc,dcc}. It spreads the heads of all requests over $\min(16, \textit{batch}\times\textit{heads})$ PIM groups, gives the remaining groups to $d_{head}$ or $L$, and uses 4 cores per group on $d_{head}$ and 16 on $L$. For GQA, we apply it to K/V heads. The tuned mapping ~\cite{lammie2026design, fan2025sparse} is the tiling draft with the lowest simulated time. We simulate every draft that remains after pruning instead of predicting its time, so the tuned mapping is the best draft of the pruned search space and does not depend on prediction error, which we evaluate in Section~\ref{sec:predictor}. In kernel mode, the input vectors are read from Host memory before they are rearranged, and in inference mode, which the end-to-end model uses, they come directly from the GPU.

\subsection{Models and Shapes}
\label{sec:method-models}

Table~\ref{tab:models} lists the models. Prior evaluations of AttAcc and DCC use only MHA models~\cite{attacc,dcc}, so we start from two of them, GPT-3 13B and LLaMA 65B, and add GQA and MoE models. GPT-3 13B is the controlled case, in which we keep the query heads and reduce only the K/V heads. LLaMA 65B and Llama-3-70B differ in attention only in $g$, and Mixtral-8x7B adds MoE layers. At kernel level, we use DCC's attention shapes with group sizes up to MQA, a context sweep from 128 to 4096 for 8 query heads per device, and expert layers with 1 to 32 tokens per expert.

\begin{table}[t]
\caption{Models}
\label{tab:models}
\centering\footnotesize
% From the model list in ispass_outline.html (Section 3, "Models for Table II"). d_head = 128 for every model.
\setlength{\tabcolsep}{4pt}
\begin{tabular}{@{}l r r r r r r@{}}
\toprule
Model & Layers & Hidden & \begin{tabular}[b]{@{}c@{}}Query\\heads\end{tabular} & \begin{tabular}[b]{@{}c@{}}KV\\heads\end{tabular} & $g$ & \begin{tabular}[b]{@{}c@{}}Feed-\\forward\end{tabular} \\
\midrule
GPT-3 13B~\cite{tom2020language} & 40 & 5120 & 40 & 40 & 1 & 4$\times$ \\
GPT-3 13B (GQA) & 40 & 5120 & 40 & 20, 10, 5 & 2, 4, 8 & 4$\times$ \\
LLaMA 65B~\cite{touvron2023llama} & 80 & 8192 & 64 & 64 & 1 & 8/3$\times$ \\
Llama-3-70B~\cite{grattafiori2024llama} & 80 & 8192 & 64 & 8 & 8 & 28672 \\
Mixtral-8x7B\textsuperscript{a}~\cite{jiang2024mixtral} & 32 & 4096 & 32 & 8 & 4 & 14336 \\
Qwen2.5-72B~\cite{qwen2025qwen2} & 80 & 8192 & 64 & 8 & 8 & 29568 \\
\bottomrule
\multicolumn{7}{@{}l}{\textsuperscript{a}8 experts, 2 per token. $d_{head} = 128$ for every model.}
\end{tabular}
\end{table}

\subsection{GPU Baselines and End-to-End Model}
\label{sec:method-baselines}

We model GPU time with the GPU performance model of AttAcc and DCC~\cite{attacc,dcc}, which we call the default GPU model. It assigns one thread block per head and scales the usable memory bandwidth with the number of thread blocks, so its attention time does not fall as $g$ grows, although GQA reduces the K/V data by $g$. We therefore also use a lower bound on GPU time, the full-utilization bound, which gives each layer the whole GPU and takes the largest of the compute time at peak throughput and the traffic time at peak DRAM and L2 bandwidth. It reads the K/V data of a group once, so it falls with $g$. We expect a real GPU to lie between the two, so we report both.

End-to-end time comes from DCC's inference simulator, which combines the per-layer times of the GPU and the PIM devices in two configurations~\cite{dcc}. In AttAcc Base, the PIM devices run the attention layers, the GPU runs the other layers, and the two run one after the other. AttAcc Full also overlaps PIM and GPU work and runs the feed-forward layers on the GPU and the PIM devices in parallel. Each configuration is evaluated with AttAcc's fixed mapping, labeled AttAcc, and with DCC's tuned mappings, labeled AttAcc+DCC, which also run QKV generation and projection on PIM~\cite{attacc,dcc}. To support GQA, we reduce the K and V projections by $g$, index the attention tables by K/V heads per device and $g$, and let the KV cache occupy $1/g$ of its MHA capacity. The attention tables are sampled every 64 tokens of sequence length, which overestimates PIM time slightly. We bound MoE routing by two cases that bracket any routing, with the tokens spread evenly over the experts or all sent to the same two.

% Section 4. GQA attention on bank-level PIM. Budget: 2.5 pages. Exhibits: Figs. 3-6; second backend (X2) in text.
% Numbers: data/e1_attention_vs_gqa.csv, e2_context_*.csv, e3_breakdown_*.csv, e4_power_constraint.csv, x2_gemv_gqa_*.csv.
% Fig. 3 is defined before the section heading so that the full-width float can reach the top of the next page.
\begin{figure*}[!t]
\centering
\figfile{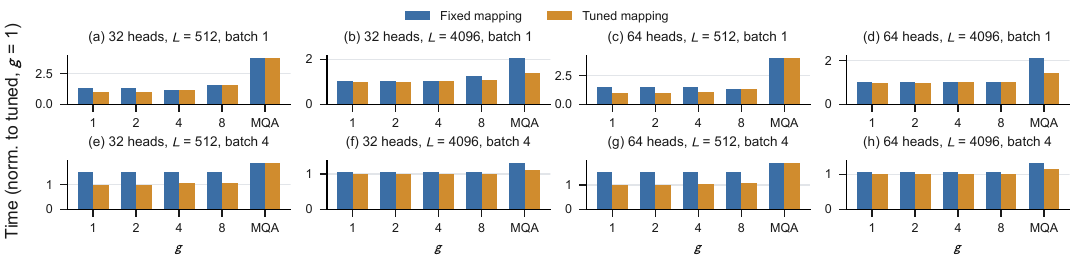}{\textwidth}
\caption{Attention time versus group size $g$ for DCC's kernel shapes.}
\label{fig:gqa-sweep}
\end{figure*}

\section{GQA Attention on Bank-Level PIM}
\label{sec:gqa}

\subsection{Attention Time versus Group Size}
\label{sec:gqa-time}
% Claim H1 (runs E1, E2). MAC utilization = batch x query heads x L x d_head x 2 / (PIM_MAC_AB x 1024).

Fig.~\ref{fig:gqa-sweep} shows the attention time of DCC's kernel shapes as $g$ grows with the query heads held fixed. The top row is batch 1 and the bottom row batch 4, and the columns are 32 query heads per device at $L=512$ and 4096, then 64 query heads at $L=512$ and 4096. Each $g$ has a blue bar for the fixed mapping and an orange bar for the tuned mapping, normalized to the tuned mapping at $g=1$. With the query heads fixed, every query still needs its own score and context GEMV, so the multiply-accumulate work is the same for every $g$, and the tuned mapping issues the same 4,096 \texttt{PIM\_MAC\_AB} commands at $g=1$, 2 and 4 for 32 query heads at batch 1 and $L=512$. GQA reduces only the K/V data, which PIM reads cheaply inside its banks. GQA therefore cannot make PIM attention faster, only slower, when fewer K/V heads leave compute units idle or force the device to move more data.

We measure the first effect with the MAC utilization, the useful multiply-accumulate operations over those that the issued \texttt{PIM\_MAC\_AB} commands could perform, 1,024 per command in a group of 64 banks with 16 multipliers each. Under the tuned mapping, it stays at 100\% for every shape at $L=4096$, and at $L=512$ for every shape whose K/V parallelism, the batch size times the K/V heads per device, is at least 8. It falls to 67\% at a K/V parallelism of 4 and to 22\% at 1, because one K/V head of 512 rows cannot give each of the 1,024 cores of a device a full slice. This loss accounts for most of the 3.77--4.04$\times$ slowdown of MQA in Fig.~\ref{fig:gqa-sweep}a and c, where the tuned mapping issues 4.5 times as many MAC commands as with MHA. At $L=4096$, the sequence can fill every core even with one K/V head, but only if the head is split across PIM groups, and every group that holds a slice needs its own copy of each query. With MQA, the tuned mapping therefore writes 16 times as many query vectors as with MHA, and the time grows by 1.41--1.42$\times$ in Fig.~\ref{fig:gqa-sweep}b and d. Copying queries costs less than idle compute units. Both effects disappear once the K/V parallelism reaches 16, the number of PIM groups. Each group then holds whole K/V heads, the $g$ queries of a head add passes only within its own group, and the tuned time stays within 9\% of MHA for every such shape.

The fixed mapping issues as many MAC commands as the tuned mapping for every MHA shape, so its 1.36--1.54$\times$ gap at $L=512$ (leftmost pairs of bars) comes from data movement. It writes 2--16 times as many query vectors, which add only 3--6\% at $L=4096$, where the MAC passes take eight times as long. GQA widens this gap, because with fewer K/V heads the fixed mapping also loses MAC utilization (Section~\ref{sec:gqa-gain}). For GPT-3 13B at batch 1, the K/V parallelism falls from 8 to 1 as $g$ grows from 1 to 8, and at $L=2048$ the fixed mapping slows by 3.54$\times$ and the tuned mapping by 1.76$\times$. AttAcc's expectation that its benefit diminishes with $g$~\cite{attacc} therefore holds for its fixed mapping, and for any mapping once the K/V parallelism falls below the number of PIM groups, but not for a tuned mapping above that point.

\subsection{Time Breakdown}
\label{sec:gqa-breakdown}
% Claim H2 (runs E2, E3).

\begin{figure}[!b]
\centering
\figfile{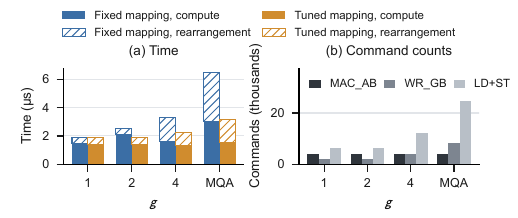}{\columnwidth}
\caption{Time breakdown at $L=2048$, with (a) compute and rearrangement time and (b) command counts of the tuned mapping.}
\label{fig:breakdown}
\end{figure}

Fig.~\ref{fig:breakdown} examines the $L=2048$ shape of GPT-3 13B (batch 1, 8 query heads per device), where $g=8$ is MQA. Fig.~\ref{fig:breakdown}a separates compute time (solid) from rearrangement time (hatched), as DCC does~\cite{dcc}, for the fixed (blue) and tuned (orange) mappings. The two overlap in the full kernel, so the stacked height is not the kernel time. Fig.~\ref{fig:breakdown}b counts the commands of the tuned mapping. A PIM group can issue one \texttt{PIM\_MAC\_AB} every $n_{CCDAB}=6$ cycles, and the MAC commands of a group times 6 cycles account for 59--92\% of the compute time over the context sweep, so every lost point of MAC utilization becomes compute time. At short context ($L\le512$), attention is MAC-bound. The tuned mapping keeps each K/V head in a few groups, so the rearrangement time stays at 344 cycles for $g=4$ and 8 at $L=512$, while the MAC utilization falls from 100\% to 22\% and the compute time grows from 448 to 1,871 cycles. Splitting the head would restore the utilization but costs about what it saves. At $L=512$ and $g=2$, the split saves 216 compute cycles and adds 206 rearrangement cycles, a net gain of 1\%.

At long context ($L\ge1024$), attention is data-movement-bound instead. A head split over all 16 groups still fills every core, so the dark gray bars of Fig.~\ref{fig:breakdown}b stay at 4,096 \texttt{PIM\_MAC\_AB} commands for every $g$, and the cost moves to the query copies. \texttt{PIM\_WR\_GB} grows from 2,048 to 8,192 and \texttt{LD} plus \texttt{ST} from 6,144 to 24,576, and in Fig.~\ref{fig:breakdown}a the hatched orange part grows by 3.0$\times$ to half of the time while the solid part grows by 13\%. At $g=8$, the fixed mapping reaches only 67\% MAC utilization and copies each query to twice as many cores, so both parts of its blue MQA bar are about twice those of the orange bar. At long context, the cost of GQA is thus set by the number of query copies, which the mapping controls.

% Bottom of a column, so that it is not stacked under the full-width Fig. 5.

\subsection{Gain across Group Size and Context Length}
\label{sec:gqa-gain}

\begin{figure}[!t]
\centering
\figfile{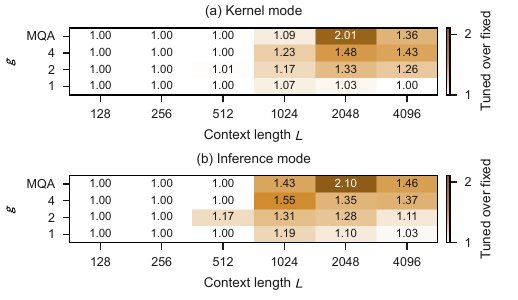}{\columnwidth}
\vspace{-2mm}
\caption{Tuned-over-fixed gain across $g$ and context length $L$.}
\vspace{-2mm}
\label{fig:heatmap}
\end{figure}

Fig.~\ref{fig:heatmap} gives the tuned-over-fixed gain for the context sweep (8 query heads per device, batch 1) in kernel mode (a) and inference mode (b), with $L$ in columns and $g$ in rows. The gain combines the two advantages of the tuned mapping, higher MAC utilization and fewer query copies. In the three left columns, no split of the sequence pays for its copies. From $L=1024$ up, the fixed mapping still gives one PIM group to each K/V head, which leaves cores idle when there are few of them. At $L=1024$ and $g=4$, its MAC utilization is 40\% against 100\%. The gain peaks in the dark top cell at $L=2048$ (2.01$\times$ in kernel mode, 2.10$\times$ in inference mode), where the fixed mapping for MQA loses on both counts. At $L=4096$, it fills every core as well, so only the copies differ, and the gain falls to 1.36$\times$. MHA (bottom row) gains at most 1.07$\times$ in kernel mode, so most of the gain at long context comes from GQA. Inference mode gains more at moderate lengths, 1.19--1.55$\times$ against 1.07--1.23$\times$ at $L=1024$, and 1.17$\times$ at $L=512$ and $g=2$. Its queries come from the GPU, so a copy needs no \texttt{LD} command, and splitting the sequence pays off at shorter lengths. Beyond $L=4096$, the MAC passes grow with $L$ while the query copies of a tiling do not, so we expect the cost of GQA and the gain of tuning to keep falling, as they do from $L=2048$ to 4096.

\subsection{Power Constraint}
\label{sec:gqa-power}
% Claim H3 (run E4).

\begin{figure}[t]
\centering
\figfile{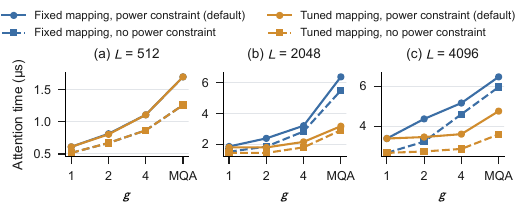}{\columnwidth}
\caption{Attention time versus $g$ with and without the power constraint.}
\label{fig:power}
\end{figure}

Fig.~\ref{fig:power} compares the default timing ($n_{CCDAB}=6$, solid lines) with the timing without the power constraint ($n_{CCDAB}=4$, dashed lines) for both mappings, with 8 query heads per device and batch 1, at $L=512$, 2048 and 4096. The vertical gap between a solid and a dashed line of one color is the cost of the constraint. Because the constraint only spaces out MAC commands, removing it speeds up a kernel by at most $6/4=1.5\times$, in proportion to the share of its time spent on MAC commands. The measured speedups of 1.09--1.35$\times$ follow this share. At $L=512$, where the two mappings coincide, the speedup grows with $g$ from 1.18$\times$ to 1.35$\times$, because lower MAC utilization means more MAC commands for the same work. At long context, the fixed mapping at $g=8$ gains only 1.16$\times$ ($L=2048$) and 1.09$\times$ ($L=4096$), because more than half of its time is query copying. The tuned mapping gains 1.09$\times$ at $L=2048$, where half of its time is rearrangement, and 1.32$\times$ at $L=4096$, where the two orange lines of Fig.~\ref{fig:power}c separate. The power constraint amplifies the MAC-bound cost of GQA, since a MAC command with idle multipliers still uses a command slot that the power budget limits. Without the constraint, the tuned-over-fixed gain at $L=4096$ and $g=8$ widens from 1.36$\times$ to 1.66$\times$.

% [t] without !, so that the one-float-per-column limit sends it to the right column of the page.

\vspace{-2mm}
\subsection{Second Backend}
\label{sec:gqa-hbmpim}
% Run X2: the E2 shapes as a shared-matrix GEMV (score product only) on HBM-PIM and on AttAcc.

HBM-PIM has no softmax unit, so we compare the two backends on the score product alone, a GEMV whose matrix is shared by the $g$ query vectors, for the shapes of the context sweep. HBM-PIM has half the compute per bank of AttAcc, so the passes that GQA adds cost more. From $g=1$ to 8, the tuned time grows by 1.80--5.05$\times$ on HBM-PIM against 1.55--3.65$\times$ on AttAcc, and at $L=128$ HBM-PIM goes from 1.59$\times$ to 3.27$\times$ slower than AttAcc. The command counts of the tuned mapping show that the two cases hold on both backends. At $L=128$, HBM-PIM issues eight times as many MAC commands at $g=8$ as at $g=1$ (4,096 against 512) for the same multiply-accumulate work, and its time grows by 4.66$\times$. At $L=4096$, the MAC commands stay at 8,192 for every $g$, and the time grows by 2.10$\times$ with the write commands that carry the query copies, which rise from 8,192 to 24,576. At $L\le256$, the two mappings coincide, and at longer contexts the tuned mapping gains up to 2.35$\times$ on HBM-PIM and 1.76$\times$ on AttAcc.

% Section 5. Tuned mappings and their prediction. Budget: 1.25 pages. Exhibits: Table III, Fig. 7, Table IV.
% Numbers: tables/tab3.tex, data/e1_tilings.csv, data/e7_predictor_*.csv.
\section{Tuned Mappings and Their Prediction}
\label{sec:mappings}

\subsection{Best Tilings}
\label{sec:mappings-best}

Table~\ref{tab:tilings} lists the fixed ~\cite{zhao2024convfifo, malekar2025pim}and tuned ~\cite{liu2025optipim, shin2025fala} tiling of each shape of the context sweep from $L=512$ up (8 query heads per device, batch 1, kernel mode). At $L=128$ and 256, the tuned tiling is the fixed one for every $g$. Each tiling has three triples, for the K/V heads, $d_{head}$ and the sequence, and each triple gives the PIM groups, the cores per group and the remainder of that dimension. The tuned tilings follow from which splits copy the queries. Splitting $d_{head}$ gives each core a different slice of every query, and splitting the K/V heads gives each core the queries of its own heads, so neither copies a query. Splitting the sequence writes each query once per sequence partition.

From $L=1024$ up, the tuned tilings use the two copy-free splits as far as they go. They split $d_{head}$ over 8 cores, which leaves 16 elements per core, one for each multiplier of a GEMV unit, and place the K/V heads on cores within a PIM group. Only the remaining cores go to the sequence, together with all 16 PIM groups, which 8 or fewer K/V heads cannot fill. As $g$ grows, fewer K/V heads share the cores, so the cores per group on the sequence rise from 2 at $g\le2$ to 8 at $g=8$, and the sequence partitions from 32 to 128. \texttt{PIM\_WR\_GB} grows in the same proportion (Fig.~\ref{fig:breakdown}b), and this growth is the cost of GQA that no tiling avoids at long context. The fixed tiling splits $d_{head}$ over only 4 cores and gives the freed cores to the sequence, so at $g=8$ and $L=2048$ it has twice as many sequence partitions and twice as many \texttt{PIM\_WR\_GB}, \texttt{LD} and \texttt{ST} commands. At $L=512$, the tuned tiling performs within 1\% of the fixed one, and the only exception at long context is $g=1$ at $L=4096$, where 8 K/V heads let the head-wise fixed tiling fill the device.

This structure gives a simple mapping rule. The copy-free tiling places $d_{head}$ on 8 cores, the K/V heads on the other cores of a group as far as they go, and the sequence on all 16 groups and the remaining cores, and the rule selects the faster of this tiling and the fixed one. For all 32 GQA shapes of the two kernel sweeps with fewer K/V heads than PIM groups, the shapes that GQA slows down, the rule selects the best tiling, so two simulations replace the search. The fixed tiling is the better of the two at short context and the copy-free tiling at long context. We check the rule on shapes that were not used to derive it, the 315 attention tables of end-to-end inference with fewer K/V heads than PIM groups. Where a context length does not divide evenly over the cores, the rule takes the fastest copy-free tiling. The rule selects the best tiling for 229 of these shapes (73\%), and its picks reach 98.6\% of the best on average, against 82.2\% for the fixed tiling and 94.4\% for the predictor retrained with $g$ on unseen shapes. The search still pays off for shapes with many K/V heads at short context, where the better of the two is up to 1.40$\times$ slower than the best.

% Generated by scripts/tab03_best_tilings.py from data/e2_context_kernel.csv. Do not edit by hand.
\begin{table}[!t]
\caption{Best tiling per $g$ and $L$}
\label{tab:tilings}
\centering\footnotesize\setlength{\tabcolsep}{3.5pt}
\begin{tabular}{@{}r r l l r@{}}
\toprule
$g$ & $L$ & Fixed tiling & Tuned tiling & Gain \\
\midrule
1 & 512 & (8,1,1) (2,4,16) (1,16,32) & (1,8,1) (1,8,16) (16,1,32) & 1.00$\times$ \\
1 & 1024 & (8,1,1) (2,4,16) (1,16,64) & (1,4,2) (1,8,16) (16,2,32) & 1.07$\times$ \\
1 & 2048 & (8,1,1) (2,4,16) (1,16,128) & (1,4,2) (1,8,16) (16,2,64) & 1.03$\times$ \\
1 & 4096 & (8,1,1) (2,4,16) (1,16,256) & (8,1,1) (2,4,16) (1,16,256) & 1.00$\times$ \\
2 & 512 & (4,1,1) (4,4,8) (1,16,32) & (1,4,1) (1,8,16) (16,2,16) & 1.01$\times$ \\
2 & 1024 & (4,1,1) (4,4,8) (1,16,64) & (1,4,1) (1,8,16) (16,2,32) & 1.17$\times$ \\
2 & 2048 & (4,1,1) (4,4,8) (1,16,128) & (1,4,1) (1,8,16) (16,2,64) & 1.33$\times$ \\
2 & 4096 & (4,1,1) (1,4,32) (4,16,64) & (1,4,1) (1,8,16) (16,2,128) & 1.26$\times$ \\
4 & 512 & (2,1,1) (8,4,4) (1,16,32) & (2,1,1) (8,4,4) (1,16,32) & 1.00$\times$ \\
4 & 1024 & (2,1,1) (8,4,4) (1,16,64) & (1,2,1) (1,8,16) (16,4,16) & 1.23$\times$ \\
4 & 2048 & (2,1,1) (1,4,32) (8,16,16) & (1,2,1) (1,8,16) (16,4,32) & 1.48$\times$ \\
4 & 4096 & (2,1,1) (1,4,32) (8,16,32) & (1,2,1) (1,8,16) (16,4,64) & 1.43$\times$ \\
8 & 512 & (1,1,1) (16,4,2) (1,16,32) & (1,1,1) (16,4,2) (1,16,32) & 1.00$\times$ \\
8 & 1024 & (1,1,1) (16,4,2) (1,16,64) & (1,1,1) (1,8,16) (16,8,8) & 1.09$\times$ \\
8 & 2048 & (1,1,1) (1,4,32) (16,16,8) & (1,1,1) (1,8,16) (16,8,16) & 2.01$\times$ \\
8 & 4096 & (1,1,1) (1,4,32) (16,16,16) & (1,1,1) (1,8,16) (16,8,32) & 1.36$\times$ \\
\bottomrule
\end{tabular}
\end{table}

\subsection{Spread of Tiling Quality}
\label{sec:mappings-spread}

\begin{figure}[!t]
\centering
\figfile{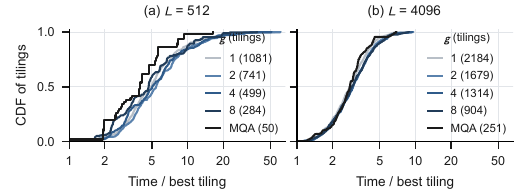}{\columnwidth}
\vspace{-2mm}
\caption{Distribution of tiling time relative to the best tiling.}
\vspace{-2mm}
\label{fig:spread}
\end{figure}

Fig.~\ref{fig:spread} shows the cumulative distribution of tiling time over the time of the best tiling, for 32 query heads per device at batch 1, at $L=512$ (a) and $L=4096$ (b). Each line is one $g$, from light gray ($g=1$) to black (MQA), and the legend gives the number of tilings, which falls with $g$ because fewer K/V heads remain to distribute. Across all 40 kernel shapes, the median tiling is 3.9--5.4$\times$ slower than the best at $L=512$ and 2.5--3.0$\times$ at $L=4096$, and for 35 of the 40 shapes fewer than 0.5\% of the tilings come within 10\% of the best. The reason is MAC utilization. A tiling whose partitions do not divide the device evenly leaves cores without work. Only 1.6\% of all tilings use all 1,024 cores, between 4 and 36 per shape, but every best tiling does, and so do 198 of the 201 tilings within 10\% of the best. The search thus reduces to a choice among a few dozen full-device tilings, among which the number of sequence partitions decides the time. The lines lie close together at $L=4096$, and at $L=512$ only MQA, with 50 tilings, departs from the others, so this structure changes little with $g$. A mapping must therefore be chosen for every shape, by the rule of Section~\ref{sec:mappings-best}, by prediction, or by simulating the search space, which is smaller at large $g$ (50 to 904 tilings for MQA).

\vspace{-2mm}
\subsection{DCC's Predictor on GQA Shapes}
\label{sec:predictor}
% Claim H6 (run E7). DCC Table 4: AttAcc+ATTN 203 of 272 (74.63%) best picked; suboptimal picks reach 97.04% of the optimum.

DCC's XGBoost predictor picks one draft per shape instead of simulating all of them. Table~\ref{tab:predictor} applies it in two versions, each trained as DCC does on a random 20\% sample of profiled tilings. The first is trained on multi-head shapes only and describes a GQA shape by its K/V heads, as DCC's features have no group size. The second is trained on all shapes with $g$ as a feature, once on a sample that includes tilings of every shape, as in DCC's evaluation, and once on the other shapes only, with the GQA shapes split into five folds that are each left out of training (unseen shapes). The table gives the shapes for which the predictor picks the best tiling and the performance of its picks relative to the best, averaged over all shapes and over the shapes whose pick is not the best (Subopt.). On attention kernels, the first version picks the best tiling for 23 of 50 GQA shapes (46\%), and its other picks reach 74.7\% of the best, whereas DCC reports 74.63\% and 97.04\% for its own shapes~\cite{dcc}. Over four random training samples, the three versions pick the best tiling for 8--23, 16--24 and 14--17 of the 50 kernels and for 83--114, 147--174 and 150--154 of the 378 inference tables.

% Generated by scripts/tab04_predictor.py from data/e7_predictor_*_summary.csv. Do not edit by hand.
\begin{table}[!h]
\vspace{-3mm}
\caption{DCC's predictor on GQA shapes}
\vspace{-2mm}
\label{tab:predictor}
\centering\footnotesize
\setlength{\tabcolsep}{3pt}
\begin{tabularx}{\columnwidth}{@{}l >{\raggedright\arraybackslash}X r r r r@{}}
\toprule
Workload & Predictor & Shapes & Best picked & \% of best & Subopt. \\
\midrule
Kernel & Retrained with $g$ & 50 & 24 (48.0\%) & 84.3\% & 69.8\% \\
Kernel & Trained on multi-head shapes & 50 & 23 (46.0\%) & 86.3\% & 74.7\% \\
Kernel & Retrained with $g$, unseen shapes & 50 & 14 (28.0\%) & 82.1\% & 75.1\% \\
Inference & Retrained with $g$ & 378 & 147 (38.9\%) & 96.4\% & 94.1\% \\
Inference & Trained on multi-head shapes & 378 & 114 (30.2\%) & 91.6\% & 88.0\% \\
Inference & Retrained with $g$, unseen shapes & 378 & 152 (40.2\%) & 94.9\% & 91.5\% \\
\bottomrule
\end{tabularx}
\vspace{-4mm}
\end{table}

The errors follow the two cases of Section~\ref{sec:gqa-breakdown}. Without $g$, two shapes with the same K/V heads and context length look identical to the predictor, although the query copies, and with them the best number of sequence partitions, grow with $g$. At long context with a K/V parallelism of at least 16, this costs little, and its picks reach at least 94\% of the best. At long context with a K/V parallelism below 16, where the copies set the time, it picks the best for only 4 of 16 shapes, and its picks reach 76.4\% of the best. Retraining with $g$ raises these shapes to 10 of 16 and 88.6\% when their own tilings are profiled, but only to 3 of 16 when they are unseen, and over the 50 kernel shapes, which lie far apart, the ranges of the three versions overlap. The 378 attention tables of end-to-end inference cover neighboring context lengths densely, and there retraining raises the best picks from 30.2\% to 38.9\% on profiled shapes and to 40.2\% on unseen ones, a gain that holds in every sample. A compiler for GQA models therefore needs $g$ among its features and profiles that cover the target shapes densely. Otherwise, the rule of Section~\ref{sec:mappings-best} selects the best tiling for the shapes that GQA slows down with two simulations.

% Section 6. End-to-end inference and MoE. Budget: 1.75 pages. Exhibits: Figs. 8-10.
% Numbers: data/e5_gqa_inference.csv, x3_real_models.csv, e6_gpu_baselines_kernel.csv, x1_moe_expert_gemv.csv.
% Speedups are geometric means over the six (L_in, L_out, batch) cases unless stated otherwise.
\begin{figure*}[!t]
\centering
\figfile{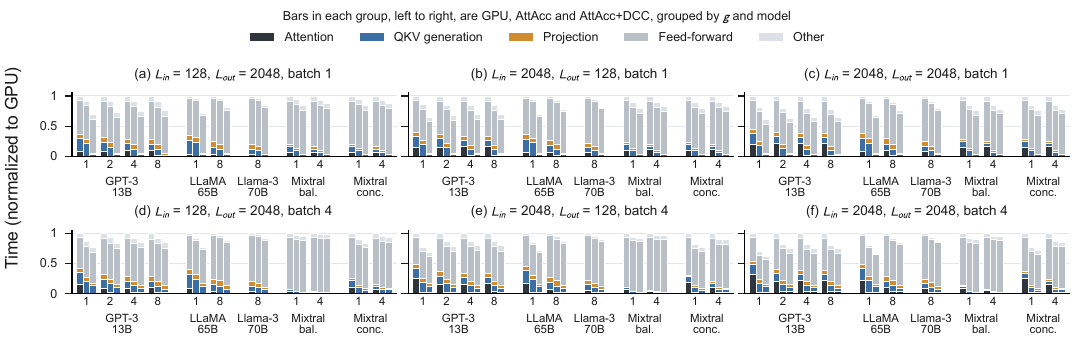}{\textwidth}
\caption{End-to-end decode time per layer type, normalized to the GPU.}
\label{fig:e2e}
\end{figure*}

\section{End-to-End Inference and MoE}
\label{sec:e2e}

\subsection{Time per Layer Type}
\label{sec:e2e-breakdown}
% Claim H4 (runs E5, X3). Ceiling = GPU time / (GPU time - attention - QKV - projection), geometric mean over the six cases.

Fig.~\ref{fig:e2e} breaks the end-to-end decode time into layer types for AttAcc Base, so that the effect of the attention mapping is not mixed with the optimizations of AttAcc Full. The panels are the six cases, with batch 1 in the top row and batch 4 in the bottom row. Each $g$ of each model has three stacked bars, the GPU, AttAcc Base and AttAcc Base+DCC, normalized to the GPU, with attention (black), QKV generation ~\cite{kayyam2026transformers, duan2026hpim} (blue), projection (orange), feed-forward (gray) and other layers (light gray). Speedups are geometric means over the six cases. In AttAcc Base+DCC, PIM runs attention, QKV generation and projection, and the GPU runs everything else, so the speedup over the GPU cannot exceed the GPU time divided by the time of the layers that stay on the GPU. For GPT-3 13B with MHA, the PIM layers take 44\% of the GPU time, which bounds the speedup at 1.79$\times$, and AttAcc Base+DCC reaches 1.50$\times$, 76\% of the saving that the bound allows.

GQA lowers this bound rather than the efficiency of PIM. The K and V projections shrink by $g$, so QKV generation falls from 18\% to 10\% of the GPU time (blue segments of the GPU bars of GPT-3 13B), and attention from 19\% to 16--17\%. At $g=8$, the PIM layers take 33\% of the GPU time and the bound is 1.50$\times$. AttAcc Base+DCC reaches 1.34--1.36$\times$ for $g=2$ to 8, still 72--75\% of the possible saving, so the drop from 1.50$\times$ comes almost entirely from the smaller bound. On attention alone, the tuned mapping's advantage over the fixed one grows from 2\% to 42\% with $g$, but attention after tuning takes only 2--3\% of the remaining time, and the gray feed-forward segment takes 73--77\%. The gain of AttAcc+DCC over AttAcc falls from 1.22$\times$ to 1.14$\times$, and at least 89\% of it comes from running QKV generation and projection on PIM rather than from the attention mapping, whose share is at most 3\% for $g\le4$ and 4--11\% at $g=8$. For the real models, the PIM layers take 40\%, 27\% and 22\% of the GPU time for LLaMA 65B, LLaMA 65B with $g=8$ and Llama-3-70B, and the speedups over the GPU follow at 1.42$\times$, 1.21$\times$ and 1.17$\times$. Mixtral-8x7B ($g=4$), whose expert layers take most of the GPU time, gains 1.12--1.16$\times$ over the GPU and 1.04$\times$ over AttAcc. AttAcc Full lifts the bound by running the feed-forward layers on the GPU and the PIM devices in parallel, which cuts their share of the remaining time for GPT-3 13B from 73--77\% to 26--31\%. AttAcc Full+DCC is 4.5--5.6$\times$ faster than the GPU for every model, and its gain over AttAcc Full falls from 1.75$\times$ to 1.52$\times$ for GPT-3 13B from $g=1$ to 8. For GQA models, the end-to-end benefit of PIM thus depends more on which layers run on PIM than on the attention mapping. GQA also shrinks the KV cache by $g$, so the same devices hold larger batches, and a larger batch raises the K/V parallelism toward the case in which GQA costs little.

\subsection{Speedup over the GPU}
\label{sec:e2e-gpu}
% Claim H5 (runs E6, E5).

\begin{figure}[!t]
\centering
\figfile{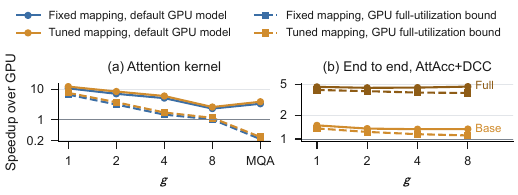}{\columnwidth}
\caption{Speedup over the GPU versus $g$ under two GPU baselines for (a) the attention kernel and (b) end-to-end inference.}
\label{fig:gpu}
\end{figure}

Fig.~\ref{fig:gpu} plots the speedup over the GPU against $g$ on a log scale for the attention kernel (a, geometric mean over the kernel shapes) and for GPT-3 13B end to end (b), with solid lines for the default GPU model, dashed lines for the full-utilization bound and a gray line at parity. The full-utilization bound reads each K/V head once for all of its $g$ queries, so its attention time falls with $g$, whereas PIM attention cannot become faster with $g$, and the gap between the solid and dashed lines in Fig.~\ref{fig:gpu}a widens. Under the default model, the tuned mapping is 12.2$\times$ faster than the GPU with MHA and 2.6$\times$ at $g=8$. Under the bound, it falls from 7.6$\times$ to 1.14$\times$ at $g=8$ and below parity at MQA. With 32 or 64 query heads at $g=8$, PIM is 1.20--1.36$\times$ faster than the bound, except for the MAC-bound shapes at batch 1 and $L=512$ (0.77$\times$ and 0.92$\times$). With MQA, it is slower for every shape (0.21--0.91$\times$ for 8 query heads), because a single K/V head leaves PIM with idle multipliers or many query copies while the GPU reads it once. Duplex's finding that bank-level PIM lacks compute at $g=8$~\cite{duplex} therefore holds against a GPU that benefits from GQA for shapes with few K/V heads or short context. End to end (Fig.~\ref{fig:gpu}b), attention is a small part of the time, so the baseline matters less. AttAcc Base+DCC falls from 1.50$\times$ to 1.34$\times$ under the default model and from 1.37$\times$ to 1.11$\times$ under the bound, and AttAcc Full+DCC stays at 4.63--4.67$\times$ and falls from 4.23$\times$ to 3.87$\times$, because the feed-forward layers that it shares with PIM do not depend on $g$.

\subsection{MoE Expert Layers}
\label{sec:moe}
% Claim H7 (run X1).

\begin{figure}[!t]
\centering
\figfile{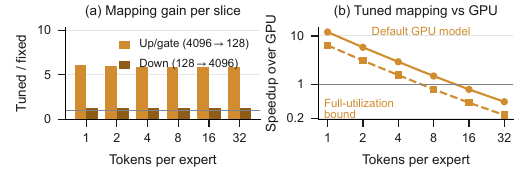}{\columnwidth}
\caption{Mixtral-8x7B expert layers versus tokens per expert, with (a) tuned-over-fixed gain and (b) speedup over the GPU.}
\label{fig:moe}
\end{figure}

An MoE expert layer at decode is a GEMV whose weight matrix is shared by the tokens routed to the expert, the same shape as a GQA group with tokens in place of queries. Fig.~\ref{fig:moe} shows the expert layers of Mixtral-8x7B as 23 slices of 128 output (up and gate) or 128 input (down) features per device, with 1 to 32 tokens per expert. Fig.~\ref{fig:moe}a gives the tuned-over-fixed gain of each slice type, and Fig.~\ref{fig:moe}b the speedup of the tuned mapping over the GPU under the default GPU model (solid line) and the full-utilization bound (dashed line). The two slice types gain for the two reasons of Section~\ref{sec:mappings-best}. An up or gate slice reduces 4,096 inputs to 128 outputs, and the fixed mapping splits the inputs over only 4 cores and the outputs over 16, so it writes 21 times as many vectors into the GEMV buffers as the tuned mapping, which splits the inputs over 16 PIM groups and 8 cores without copies. These slices gain 5.8--6.1$\times$. A down slice has only 128 inputs, and its gain of 1.21--1.28$\times$ comes from MAC utilization, with the fixed mapping issuing a third more MAC commands.

The bars stay flat because the expert layers remain MAC-bound at every token count. Each token adds 12,288 \texttt{PIM\_MAC\_AB} commands per slice, a full pass over the slice like that of a GQA query at short context, so the tuned time per token is nearly constant. The GPU time is set by reading the expert weights, which all tokens share, and rises by only 25\% from 1 to 32 tokens. The speedup over the GPU therefore falls almost in inverse proportion to the tokens, from 12.0$\times$ (default model) and 6.4$\times$ (bound) at one token to 1.49$\times$ and 0.80$\times$ at 8 tokens, and reaches parity between 8 and 16 tokens under the default model and between 4 and 8 under the bound. With Mixtral's 2 of 8 experts per token and balanced routing, a batch of $B$ requests gives $B/4$ tokens per expert, so bank-level PIM speeds up the expert layers only for small batches, in line with Duplex~\cite{duplex}.

% Section 7. Related work. No exhibits.
\section{Related Work}
\label{sec:related}

Bank-level PIM places compute next to DRAM banks so that memory-bound GEMVs read their operands at internal bandwidth. Samsung HBM-PIM shares one FP16 unit between two banks~\cite{hbmpim}, and AttAcc places a GEMV unit at every bank to run the attention layers of batched inference~\cite{attacc}. AttAcc evaluates MHA models with one fixed mapping and expects its benefit to diminish as the GQA group grows. Duplex instead moves the low-Op/B layers of GQA and MoE models to processing units on the logic die, arguing that bank-level PIM lacks compute for them~\cite{duplex}. Our results refine both positions. The loss depends on the K/V parallelism and the context length rather than on $g$ alone, a tuned mapping removes much of it at long context, and only the MAC-bound loss at short context requires a change in hardware. PIMphony~\cite{pimphony} and NOVA~\cite{nova} address the capacity and bandwidth of long-context and hybrid attention, state-space and MoE inference, which is orthogonal to the data mapping that we study.

PIM compilers ~\cite{asifuzzaman2023survey} search how tensors are partitioned across banks. ATiM autotunes tensor programs for UPMEM but fixes the compute schedule before generating data rearrangements~\cite{atim}, whereas DCC searches both together and selects a tiling with a learned cost model~\cite{dcc}. DCC evaluates attention only with MHA. We show that GQA changes which tiling is best, that the best tilings follow from which splits copy the queries, and that the cost model needs the group size as a feature.

On the model side, GQA~\cite{ainslie2023gqa}, MQA~\cite{mqa} and MoE~\cite{jiang2024mixtral} let several input vectors share one matrix, and sparse and latent attention reduce the K/V data that each step reads~\cite{starc,rethinking}. Rethinking argues that latent attention and MoE move most of the inference time away from attention~\cite{rethinking}, and Sieve schedules MoE experts on PIM~\cite{sieve}. Sharing a matrix among input vectors raises the operations per byte of a GEMV, and our results show how far this reduces the advantage of bank-level PIM for GQA and MoE.
% Positioning of PIMphony, Sieve, NOVA, STARC and Rethinking is from their titles and abstracts only;
% check it against the full papers (and HELIX, arXiv 2611.06513, not yet in reference.bib) before submission.

% Section 8. Conclusion, with implications for PIM hardware, compilers and model placement.
\section{Conclusion}
\label{sec:conclusion}

This paper characterized the performance of GQA on bank-level PIM architectures. Its cost depends on whether the product of batch size and the number of KV heads per device reaches the number of PIM groups. Below this threshold, attention is limited by multiply-accumulate operations for short contexts, where data mapping offers little benefit. For long contexts, data movement becomes the bottleneck, and optimized mapping substantially reduces its cost. %The cost of GQA attention on bank-level PIM depends on whether batch size times K/V heads per device reaches the number of PIM groups. Below that point, attention is MAC-bound at short context, where no mapping helps, and data-movement-bound at long context, where a tuned mapping removes much of the cost and the better of two simple tilings mostly finds it. 
End to end, GQA shrinks the share of time that PIM can accelerate, so the choice of layers on PIM matters more than the mapping, and larger batches or fewer devices per model keep attention above that point. MoE expert layers gain only at a few tokens per expert. More multipliers per bank, and compilers that model the group size, would address the remaining cost.

\section*{Acknowledgment}
We disclose that Claude (Anthropic) was used to polish the writing of the paper and to write the figure generation scripts. The authors reviewed and are responsible for all code, data and text.

\bibliographystyle{IEEEtran}
\bibliography{reference}

\end{document}